\documentclass[12pt]{article}
\usepackage[english]{babel}
\usepackage[utf8]{inputenc}
\usepackage{lastpage}
\usepackage{graphicx}
\usepackage{epstopdf}
\usepackage{pgf,tikz}
\usepackage{mathrsfs}
\usepackage{subfigure}
\usepackage{algorithm}
\usepackage{mathtools}
\usepackage{amsthm}
\usepackage{amsmath}
\usepackage{amssymb}
\usepackage{amsfonts}
\usepackage{calrsfs}
\usepackage{caption}
\usepackage{hyperref}
\usepackage{mathrsfs}
\usepackage[autostyle=true]{csquotes}
\usepackage[noend]{algpseudocode}
\usepackage{algorithmicx}
\usepackage{pgfplots}

\usetikzlibrary{arrows}

\title{Improved Approximation Ratio for the (1,2)-TSP via an Asymptotically Tight Analysis of $k$-Opt}
\author{Xianghui Zhong\\
            }
\date{\today} 

\newtheorem{thm}{Theorem}[section]
\theoremstyle{plain}
\newtheorem{lemma}[thm]{Lemma}
\newtheorem{theorem}[thm]{Theorem}

\theoremstyle{remark}
\newtheorem{remark}[thm]{Remark}
\theoremstyle{definition}
\newtheorem{definition}[thm]{Definition}

\newcommand{\dist}{\text{dist}}

\begin{document}

\maketitle
\begin{abstract}
The (1,2)-TSP is a special case of the TSP in which each edge has cost either 1 or 2. The best previously known approximation ratio for this problem is $\frac{8}{7}$. In this paper, we show that the approximation ratio of the $k$-Opt algorithm for the (1,2)-TSP is at most $\frac{11}{10}+O\left(\frac{1}{\log(k)}\right)$. This asymptotic bound matches the lower bound of $\frac{11}{10}$ for every fixed $k$. In particular, for every fixed $\epsilon>0$, the $k$-Opt algorithm with sufficiently large constant $k$ yields a polynomial-time $\left(\frac{11}{10}+\epsilon\right)$-approximation algorithm.
\end{abstract}

{\small\textbf{keywords:} traveling salesman problem; (1,2)-TSP; $k$-Opt algorithm; approximation algorithm; approximation ratio}

\section{Introduction}
The traveling salesman problem (TSP) restricted to distances 1 and 2, commonly referred to as the (1,2)-TSP, is a special case of the metric traveling salesman problem.  An instance is given by a complete undirected graph $G=(V(G),E(G))$ on $n$ vertices and edge costs $c:E(G)\to\{1,2\}$. The objective is to find a shortest Hamiltonian cycle, i.e.\ a tour visiting every vertex exactly once. The problem is known to be NP-hard by a straightforward reduction from the Hamiltonian cycle problem \cite{DBLP:books/fm/GareyJ79}. 
An early approximation algorithm with approximation ratio $\frac{7}{6}$ is due to Papadimitriou and Yannakakis \cite{PapadimitriouYannakakis1993}. Subsequently, Berman and Karpinski improved this ratio to $\frac{8}{7}$ by a local search algorithm \cite{BermanKarpinski2006}. Adamaszek, Mnich and Paluch later achieved the same approximation ratio while improving the runtime from $O(n^9)$ to $O(n^3)$ using an algorithm based on triangle-free cycle covers, relaxed matchings and edge coloring \cite{DBLP:conf/icalp/AdamaszekMP18}. 

One of the most natural local search algorithms to approximate the tour is the $k$-Opt algorithm. Starting from an arbitrary tour, it replaces at most $k$ edges by new edges to get a shorter tour. The algorithm terminates when no such improvement exists. Such a tour is called $k$-optimal.

Let $\text{OPT}(I)$ denote the cost of an optimal tour of an instance $I$ and let $c(T)$ denote the cost of tour $T$. The approximation ratio of the $k$-Opt algorithm for the (1,2)-TSP is defined as:
\begin{align*}
\rho_k \coloneqq \sup_{I\text{ (1,2)-TSP instance }\atop T \text{ $k$-optimal tour of } I}\frac{c(T)}{\text{OPT}(I)}.
\end{align*}
It depends heavily on the underlying metric. In general, the approximation ratio is unbounded for any fixed $k$ as the number of vertices increases \cite{Zhong2020}. In contrast, for the (1,2)-TSP it is trivially bounded by 2. For $k=2,3$, the approximation ratios have been determined exactly. They are $\frac{3}{2}$ for the 2-Opt algorithm \cite{khanna1998syntactic, zhong2021approximation} and $\frac{11}{8}$ for the 3-Opt algorithm \cite{zhong2021approximation}.

On the other hand, Karpinski and Schmied showed that there exists no approximation algorithm with better approximation ratio than $\frac{535}{534}$ for the (1,2)-TSP unless P=NP \cite{KarpinskiSchmied2013}. 

In previous work a lower bound of $\frac{11}{10}$ for the approximation ratio of the $k$-Opt algorithm was shown for every fixed $k$ \cite{zhong2019approximation}. This raises the question whether this lower bound is tight and can be approached by increasing $k$ thereby improving upon the best known approximation ratio.

\noindent\textbf{New results.}
In this paper we answer this question by the following theorem:

\begin{theorem} \label{11 10 apx algo}
The approximation ratio of the $k$-Opt algorithm for (1,2)-TSP is 
\begin{align*}
\rho_k \leq \frac{11}{10}+O\left(\frac{1}{\log(k)}\right).
\end{align*}
In particular, for every fixed $\epsilon>0$ there is a polynomial-time algorithm for the (1,2)-TSP with approximation ratio at most $\frac{11}{10}+\epsilon$.
\end{theorem}
For $k\to \infty$ the approximation ratio converges to $\frac{11}{10}$ matching the asymptotic lower bound of the approximation ratio given in \cite{zhong2019approximation}.
Furthermore, this result improves the two previously best approximation algorithms with approximation ratio of $\frac{8}{7}$.

\noindent\textbf{Outline of the Paper.}
In Section~\ref{sec:Preliminaries} we introduce basic notation and define in addition to improving moves that decrease the cost also neutral moves that do not change the cost of the current solution but increase the overlap with a fixed optimal tour. 

In Section \ref{sec:structural properties} we analyze structural properties of small connected components. This gives us a lower bound on the number of small connected components admitting a neutral move depending on the current approximation ratio. 

In Section \ref{sec:Parallel To Improvements} we show that a sufficiently large fraction of the neutral moves can be performed simultaneously. As each neutral move increases the overlap with the optimal tour, a constant number of iterations suffices to guarantee the existence of an improving move. Finally, we show that the improving move can still be obtained after restricting to a bounded number of neutral moves, yielding an improving $k$-move for the original tour.

Note that the optimal tour and neutral moves are used solely for the analysis and not required by the $k$-Opt algorithm.

\section{Analysis}
\subsection{Preliminaries} \label{sec:Preliminaries}
Let the complete undirected graph $G=(V(G),E(G))$ with a cost function $c:E(G)\to\{1,2\}$ be a (1,2)-TSP instance together with a tour $T$ and an optimal tour $T^*$. We can assume that $k\geq 14$ since we are interested in the asymptotic behavior as $k\to\infty$. Furthermore, we can assume that  $n\coloneqq \lvert V(G) \rvert \geq 14$ as for $k\geq n$ we always get the optimal tour. A \emph{$k$-move} transforms a tour $T$ into another tour $T'$ satisfying $\lvert T \backslash T' \rvert \leq k$. A $k$-move is called improving if the resulting tour is cheaper. The $k$-Opt algorithm starts with an arbitrary tour $T$. In each iteration it performs an improving $k$-move until there is none. For fixed $k$ all possible moves can be enumerated in polynomial time. Moreover, the cost of every tour is between $n$ and $2n$ and each iteration improves the cost of the tour by at least 1. Hence, the algorithm runs in polynomial time for fixed $k$. Let $T_i$ and $T_i^*$ denote the sets of edges in $T$ and $T^*$ with cost $i\in \{1,2\}$, respectively. If $T$ only consists of edges with cost 1, it is already optimal. So assume that each connected component of $T_1$ is a path. Instead of looking for local changes modifying the tour $T$, we look at local changes modifying $T_1$ to another set of paths consisting of more edges of cost 1.

A \emph{1-path} is a path consisting exclusively of edges of cost 1. A \emph{linear forest} $F$ of $G$ is a spanning acyclic subgraph consisting exclusively of edges of cost 1 and having degree at most two. A connected component of $F$ is called \emph{small} if it has at most 9 vertices. Let $\mathcal{P}(F)$ denote the set of all connected components of $F$ which are 1-paths. 

Note that $F_0 \coloneqq (V(G),T_1)$ is a linear forest whose 1-paths are connected by edges of cost 2 to the tour $T$. Therefore, we have $c(T) = n + \lvert \mathcal{P}(F_0) \rvert$ and $\lvert \mathcal{P}(F_0)\rvert = n- \lvert E(F_0) \rvert$. Our analysis focuses on modifying this linear forest instead of the complete tour. Let a \emph{move} for a linear forest be the deletion and subsequent addition of edges that results in a new linear forest. The following lemma transforms the moves we make to the linear forest $F_0$ to the tour $T$. For a set of paths $S$ let $V(S)$ be the union of its vertices and let $G[V(S)]$ be the subgraph induced by $V(S)$.

\begin{lemma} \label{translation k opt paths}
Let $F$ be a linear forest with $\lvert E(F) \rvert > \lvert T_1 \rvert$. For a subset $S$ of connected components in $(V(G),T_1)$ let $E(F) \Delta T_1 \subseteq E(G[V(S)])$, then there is an improving $2\lvert S \rvert + \lvert T_1 \backslash E(F) \rvert$-move for $T$.
\end{lemma}

\begin{proof}
Start with the tour $T$, remove at most $2 \lvert S \rvert$ cost 2 edges incident to the 1-paths in $S$. Augment the linear forest by $E(F) \Delta T_1$ to transform $T_1$ to $F$ in $E(G[V(S)])$. This step removes $\lvert T_1 \backslash E(F)\rvert$ edges. The result is still a collection of vertex-disjoint paths since the remaining edges of cost 2 only connect unchanged components. Now add edges to reconnect everything to a tour. Because we deleted the same number of edges as we added to maintain a tour, the transformation can be made by performing a $2\lvert S \rvert + \lvert T_1 \backslash E(F)\rvert$-move. As  $\lvert E(F) \rvert > \lvert T_1 \rvert$ the number of edges with cost 1 increased and the new tour is shorter.
\end{proof}

In order to bound the length of $T$ we want to bound the number of small connected components. 

\begin{definition}
For a 1-path $P$ let the set of \emph{endpoints} $\partial P$ be the vertices in $V(P)$ with degree at most 1 in $P$. The \emph{overlap} of a 1-path $P$ is defined as $\lvert E(P) \cap T^*_1 \rvert$. Similarly, the overlap of a forest $F$ is defined as $\lvert E(F) \cap T^*_1 \rvert$. A 1-path $P$ has \emph{maximum-overlap} if its overlap is maximum among all 1-paths on the vertex set $V(P)$. 
\end{definition}

We will focus on two special types of moves starting from a 1-path $P$ in a small connected component of a linear forest $F$. Each of the two starts by replacing $P$ by a (possibly the same) 1-path on $V(P)$ with maximum-overlap. Let $e_1$, $e_2$ be the endpoints of the new path. Then the move performs the following action:
\begin{itemize}
\item \emph{Improving moves}: Adding an edge $\{e_1, e'_1\}$ of cost 1 connecting $e_1$ with $e_1'$ an endpoint of a different 1-path.
\item \emph{Neutral moves}: Adding an edge $\{e_1,u\} \in T_1^* \backslash E(F)$ to a non-endpoint vertex $u\not\in V(P)$ and removing an edge $\{u, u'\}\in E(F)\backslash T^*$.
\end{itemize}

Clearly, improving moves increase the number of edges with cost 1 whereas neutral moves preserve this number and strictly increase the overlap. 
\subsection{Structural Properties of Small Connected Components} \label{sec:structural properties}
In this subsection we show that for every small connected component $C$ of a linear forest there is a 1-path on $V(C)$ with an improving or neutral move or edges of $T_2^*$ incident to an endpoint increasing the cost of $T^*$.

\begin{definition}
For an endpoint $v$ of a 1-path $P$ define:
\begin{align*}
d_1(v,P)&\coloneqq\lvert \{\{v,u\} \in T^*_1 \vert u \not\in V(P)\} \rvert\\
d_2(v)&\coloneqq\lvert \{\{v,u\} \in T^*_2 \} \rvert
\end{align*}
Define for the whole path:
\begin{align*}
\delta_1(P)&\coloneqq\sum_{v\in \partial P}d_1(v,P)\\
\delta_2(P)&\coloneqq\sum_{v\in \partial P}d_2(v)\\
\widetilde{\delta_1}(P)&\coloneqq\min\{2, \delta_1(P)\}
\end{align*}
\end{definition}

With that, we can formulate a criterion when 1-paths in small connected components have an improving or neutral move.

\begin{lemma} \label{delta implies move}
Suppose that $P$ is a maximum-overlap 1-path of a small connected component in a linear forest $F$ with $\delta_1(P)>0$. Then $P$ has an improving or neutral move.
\end{lemma}

\begin{proof}
If $\delta_1(P)>0$, we have $d_1(e_1,P)>0$ for some endpoint $e_1\in\partial P$. That means that there is an edge $\{e_1,u\} \in T^*_1$ with $u\not\in V(P)$. If $u$ is an endpoint of another 1-path, adding that edge would be an improving move. Otherwise, as the degree of $u$ in $F$ and $T^*$ are both 2 and $\{e_1,u\} \in T^* \backslash E(F)$, there has to be an edge $\{u, u'\}\in E(F)\backslash T^*$. We can remove this edge and add $\{e_1,u\}$ to get a neutral move.
\end{proof}

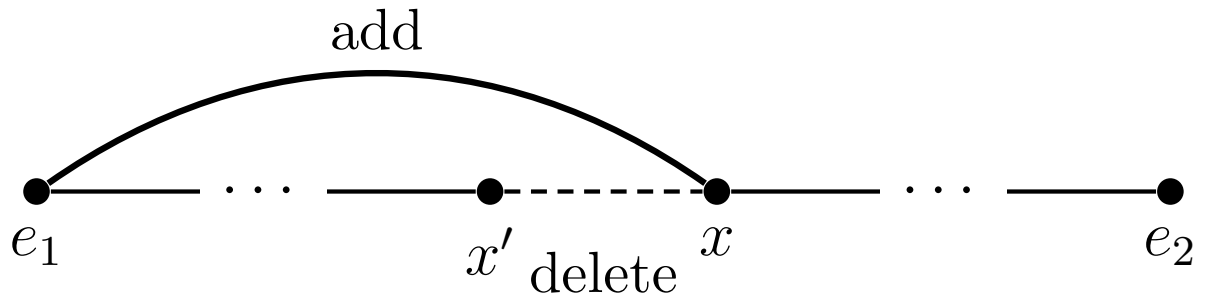
\begin{figure}[htbp]
    \centering
    \begin{tikzpicture}[
        vertex/.style={
            circle, fill=black,
            inner sep=0pt, minimum size=5pt
        },
        edge/.style={thick},
        added/.style={very thick},
        deleted/.style={thick, densely dashed}
    ]
    \node[vertex,label=below:$e_1$] (e1) at (0,0) {};
    \node[vertex,label=below:$x'$]  (xp) at (3,0) {};
    \node[vertex,label=below:$x$]   (x)  at (4.5,0) {};
    \node[vertex,label=below:$e_2$] (e2) at (7.5,0) {};

    \draw[edge] (e1) --
        node[midway,fill=white] {$\cdots$} (xp);
    \draw[deleted] (xp) --
        node[midway,below=7pt] {\small delete} (x);
    \draw[edge] (x) --
        node[midway,fill=white] {$\cdots$} (e2);

    \draw[added] (e1) to[bend left=35]
        node[midway,above] {\small add} (x);
    \end{tikzpicture}
    \caption{Adding the edge $\{e_1,x\}$ and deleting the edge
        $\{x,x'\}$ results in a 1-path with endpoints $x'$ and $e_2$.}
    \label{fig:endpoint-rotation}
\end{figure}

\begin{lemma} \label{rotation}
Let the path $P$ maximize $\delta_1(P) + \delta_2(P)$ among all maximum-overlap 1-paths on $V(P)$. Let $e_1$ and $e_2$ be the endpoints of $P$. Assume $d_1(e_1,P)+d_2(e_1)=0$ and there is an edge $\{e_1,x\}\in T^* \backslash E(P)$. Then, there is a 1-path $P'$ with maximum-overlap, $\delta_1(P') + \delta_2(P') = \delta_1(P) + \delta_2(P)$ and endpoints $x'$ and $e_2$, where $x'$ is the neighbor of $x$ in $T^*$ other than $e_1$. Moreover, let $x''$ be the neighbor of $x'$ in $T^*$ other than $x$, then the vertices $e_1, x, x', x''$ are consecutive vertices on $T^*$ and all lying on $P$.
\end{lemma}

\begin{proof}
We add $\{e_1, x\}\in T^*_1 \backslash E(P)$ and remove $\{x, x'\}$ where $x'$ is the neighbor of $x$ on $P$ in the direction of $e_1$ (Figure \ref{fig:endpoint-rotation}). The result is a new Hamiltonian 1-path of $V(P)$ starting at $x'$ going to $e_1$, using $\{e_1,x\}$ and ending with the path from $x$ to $e_2$. As $P$ had maximum-overlap, we must have $\{x,x'\} \in T_1^*$. Because we assumed that $P$ maximizes $\delta_1(P)+\delta_2(P)$ and $d_1(e_1,P)+d_2(e_1)=0$ we must have $d_1(x',P)+d_2(x')=0$. That means that $x''$, the neighbor of $x'$ other than $x$ in the optimal tour, also lies on $P$. So we can conclude that $P'$ has maximum-overlap and $\delta_1(P') + \delta_2(P') = \delta_1(P) + \delta_2(P)$.
\end{proof}

\begin{lemma} \label{exit gate}
For every small connected component of a linear forest $F$ there is a maximum-overlap 1-path $P$ such that:
\begin{align*}
\lvert V(P) \rvert + 5\widetilde{\delta_1}(P) + 5\delta_2(P) \geq 10
\end{align*}
\end{lemma}

\begin{proof}
Choose a 1-path $P$ with endpoints $e_1,e_2$ and maximum lexicographical value of 
\begin{align*}
(\lvert E(P) \cap T_1^*\rvert, \delta_1(P) + \delta_2(P), -\dist_{T^*}(e_1,e_2)),
\end{align*}
where $\dist_{T^*}$ is the unweighted distance in $T^*$. If $P$ consists of just one vertex, there are two edges of $T^*$ incident to that vertex either contributing to $\widetilde{\delta_1}(P)$ if it has cost 1 or else to $\delta_2(P)$.

Consider the case that $1 <\lvert V(P) \rvert < 5$, we have to show that $\widetilde{\delta_1}(P)+\delta_2(P) \geq 2$. Assume that $\widetilde{\delta_1}(P)+\delta_2(P) \leq 1$, then there exist wlog.\ for the endpoint $e_1$ two incident edges $\{e_1,x\}\in T^*_1$ and $\{e_1, y\}\in T^*_1$ with $x,y$ lying on $P$. As $e_1$ is an endpoint in $P$, only one of them can be an edge of $E(P)$. Let wlog.\ $\{e_1, x\}\in T^*_1 \backslash E(P)$. Lemma \ref{rotation} implies that the vertices $y,e_1,x,x',x''$ all lie on $P$ as consecutive vertices of $T^*$. As by assumption $n\geq 14$ the five vertices are different, contradiction to $\lvert V(P) \rvert < 5$. 

In the case $5 \leq \lvert V(P) \rvert <10$ let $e_1= v_0, v_1,\dots, v_s = e_2$ be the shorter arc between $e_1$ and $e_2$ in $T^*$. Assume that we have $\widetilde{\delta_1}(P) = 0$ and $\delta_2(P) = 0$. If $\{e_1,e_2\}\in T^*_1$ we can add $\{e_1,e_2\}$ to create a cycle of length $\lvert V(P)\rvert \leq 9<n$. We can remove an edge that is not in $T^*$ from the cycle to obtain a 1-path with higher overlap contradicting our assumption, hence $s>1$. If $\{e_1,v_1\} \not\in E(P)$, by Lemma~\ref{rotation} there is a 1-path $P'$ with maximum-overlap and $\delta_1(P')+\delta_2(P') = \delta_1(P)+\delta_2(P)$ from $v_2$ to $e_2$. But we have $-\dist_{T^*}(v_2,e_2)>-\dist_{T^*}(e_1,e_2)$ contradicting the choice of $P$ maximizing the lexicographical value. Therefore, $\{e_1,v_1\} \in E(P)$ and similarly $\{v_{s-1},e_2\} \in E(P)$. If $s=2$, then $V(P)=\{e_1,v_1,e_2\}$ consists of three vertices contradicting the assumption. Now there is another edge $\{e_1,x_1\}\in T_1^*\backslash E(P)$ with $x_1\in V(P)$, similarly that also holds for $e_2$. Lemma \ref{rotation} applied on $e_1$ and $e_2$ gives us two sequences of five consecutive vertices $v_1,e_1,x_1,x'_1,x''_1$ and $v_{s-1},e_2,x_2,x'_2,x''_2$ in $T^*$ that lie on $P$. Since $s\geq 3$ the vertices $v_1$ and $v_{s-1}$, the two neighbors of $e_1$ and $e_2$, are distinct. As we assumed $n\geq 14$ the longer arc on $T^*$ between $e_1$ and $e_2$ contains at least six internal vertices. Therefore, the first three vertices encountered from each endpoint on $T^*$ on that arc namely $x_1,x'_1,x''_1$ and $x_2,x'_2,x''_2$ are pairwise disjoint. Therefore, the ten vertices lying on $P$ are distinct contradicting the assumption. 
\end{proof}

\begin{figure}[htbp]
\centering
\begin{tikzpicture}[
    x=0.93cm, y=0.93cm,
    opt/.style={black, line width=0.9pt, line cap=round},
    other/.style={black, densely dashed, line width=0.85pt, line cap=round},
    vtx/.style={circle, fill=black, inner sep=0pt, minimum size=4pt},
    labeltext/.style={font=\small},
    endring/.style={circle, draw=black, line width=0.55pt,
                    inner sep=0pt, minimum size=8pt}
]
    \foreach \i in {0,...,9}{
        \coordinate (w\i) at (\i,0);
    }

    \foreach \a/\b in {0/1,2/3,3/4,5/6,6/7,8/9}{
        \draw[opt] (w\a) -- (w\b);
    }
    \draw[opt] (w0) to[bend left=42] (w4);
    \draw[opt] (w5) to[bend left=42] (w9);

    \foreach \a/\b in {1/2,4/5,7/8}{
        \draw[other] (w\a) -- (w\b);
    }

    \foreach \i in {1,2,7,8}{
        \draw[opt] (w\i) -- ++(0,-0.73);
    }

    \foreach \i in {0,...,9}{
        \node[vtx] at (w\i) {};
        \node[labeltext, above=2pt] at (w\i) {$w_{\i}$};
    }
    \foreach \i in {0,3,6,9}{
        \node[endring] at (w\i) {};
    }

    \draw[opt] (0,-1.75) -- (0.46,-1.75);
    \node[labeltext, anchor=west] at (0.58,-1.75) {$T^*_1$};
    \draw[other] (1.85,-1.75) -- (2.31,-1.75);
    \node[labeltext, anchor=west] at (2.43,-1.75) {cost 1 edges};
    \node[vtx] at (5.55,-1.75) {};
    \node[endring] at (5.55,-1.75) {};
    \node[labeltext, anchor=west] at (5.75,-1.75) {possible endpoints};
\end{tikzpicture}
    \caption{Example for a tight bound of Lemma \ref{exit gate}. The solid edges represent edges of $T^*_1$ and the linear forest consists of the edges $\{w_i, w_{i+1}\}$ for $i\in\{0, \dots 8\}$. All drawn edges, including the four outgoing edges, have cost 1. All other edges incident to vertices of this component have cost 2.}
    \label{fig:worst case construction}
\end{figure}
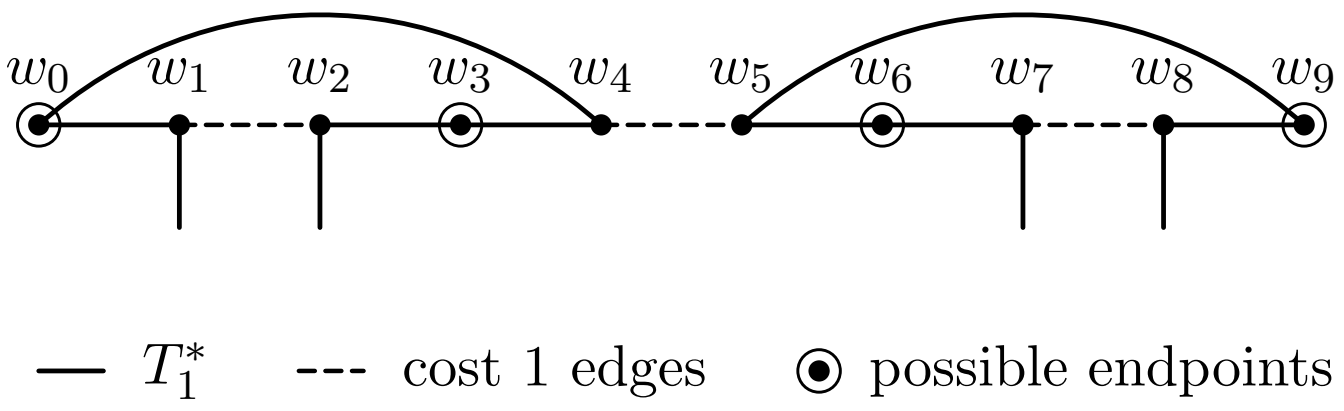

\begin{remark}
The threshold of ten vertices in Lemma \ref{exit gate} is tight. Consider a component consisting of two cycles of length five connected by a bridge (Figure \ref{fig:worst case construction}). The solid edges can be extended outside of the component to an optimal tour consisting only of edges of cost 1. Every spanning 1-path of this component has to use the bridge and omit one of the other two incident edges to each of $w_4$ and $w_5$. Thus, the endpoints of all spanning 1-paths are in $\{w_0,w_3,w_6,w_9\}$. Since both incident edges of $T^*$ for all of these vertices have cost 1 and remain within the component, every spanning 1-path $P$ satisfies $\widetilde{\delta_1}(P)=\delta_2(P)=0$. The lower bound construction of the $k$-Opt algorithm in \cite{zhong2019approximation} connects copies of this component together according to a 4-regular graph with sufficiently high girth.
\end{remark}

Next, we use this structural result about small connected components to show that if the approximation ratio is worse than $\frac{11}{10}+\epsilon$, then there are at least $\epsilon n$ small connected components admitting a neutral move. 

\begin{lemma} \label{num neutral moves}
Let $F$ be a linear forest. If $F$ admits no improving move, then at least $\lvert \mathcal{P}(F)\rvert -\lvert T^*_2\rvert-\frac{n}{10}$ small connected components have a neutral move.
\end{lemma}

\begin{proof}
For every small connected component we choose by Lemma \ref{exit gate} a 1-path $P$ with $\lvert V(P) \rvert + 5\widetilde{\delta_1}(P) + 5\delta_2(P) \geq 10$. Let $\mathcal{S}$ be the set of these paths. Let $\mathcal{C}$ be the set of connected components that are not small, i.e.\ having at least ten vertices. Summing up these inequalities we get:
\begin{align*}
10 \lvert \mathcal{P}(F) \rvert &\leq \sum_{C\in \mathcal{C}} \left(\lvert V(C) \rvert \right)+ \sum_{P\in \mathcal{S}} \left(\lvert V(P)\rvert + 5\widetilde{\delta_1}(P) + 5\delta_2(P) \right) \\
&\leq n + \sum_{P\in \mathcal{S}} \left(5\widetilde{\delta_1}(P)\right) + 10 \lvert T_2^* \rvert
\end{align*}
The last inequality is due to the fact that the paths in $\mathcal{S}$ are vertex disjoint and every edge of $T_2^*$ contributes at most twice to the sum of $\delta_2(P)$.
Let $N$ be the number of small connected components with a neutral move. By Lemma \ref{delta implies move} every 1-path $P\in \mathcal{S}$ with $\widetilde{\delta_1}(P)>0$ has a neutral move and by definition $\widetilde{\delta_1}(P)\leq 2$ for every 1-path. 
Thus:
\begin{align*}
10N \geq \sum_{P\in \mathcal{S}} 5\widetilde{\delta_1}(P) \geq 10 \lvert \mathcal{P}(F) \rvert - n - 10 \lvert T_2^* \rvert
\end{align*}
\end{proof}

\begin{lemma} \label{total num neutral moves}
If a linear forest $F$ does not admit an improving move and $\frac{n+\lvert \mathcal{P}(F)\rvert}{c(T^*)}\geq \frac{11}{10}+\epsilon$, then there are at least $\epsilon n$ small connected components admitting a neutral move.
\end{lemma}
\begin{proof}
We have
\begin{align*}  
&& \frac{n+\lvert \mathcal{P}(F)\rvert}{c(T^*)} = \frac{n+\lvert \mathcal{P}(F) \rvert}{n+\lvert T^*_2\rvert} &\geq \frac{11}{10}+\epsilon \\
\Rightarrow && n+\lvert \mathcal{P}(F) \rvert &\geq \left(\frac{11}{10}+\epsilon\right) \left(n+\lvert T_2^* \rvert\right)\\
\Rightarrow && \lvert \mathcal{P}(F) \rvert - \lvert T_2^* \rvert&\geq \left(\frac{1}{10}+\epsilon\right) \left(n + \lvert T_2^* \rvert\right) \\
\Rightarrow && \lvert \mathcal{P}(F) \rvert - \frac{n}{10} - \lvert T_2^* \rvert &\geq \epsilon n + \left(\frac{1}{10}+\epsilon\right) \lvert T_2^* \rvert \geq \epsilon n
\end{align*}
Applying Lemma \ref{num neutral moves} we get:
\begin{align*}
N &\geq \lvert \mathcal{P}(F) \rvert - \frac{n}{10} - \lvert T^*_2 \rvert \geq \epsilon n \qedhere
\end{align*}
\end{proof}

\subsection{From Parallel Neutral Moves to Local Improvements} \label{sec:Parallel To Improvements}
Having established a lower bound on the number of neutral moves in the last section, we want to perform many neutral moves in parallel so that they do not disturb each other. As each neutral move improves the overlap that is bounded by $n-1$, we show that after a constant number of iterations there has to be an improving move. The last step is to show that this improving move can be transformed into a $k$-move for the initial tour for some suitable constant $k$ only depending on $\epsilon$.

\begin{lemma} \label{parallel execution}
If a linear forest has $N$ small connected components with a neutral move, there is a set of at least $\frac{N}{8}$ neutral moves we can perform simultaneously such that:
\begin{itemize}
  \item the 1-paths are colored red and blue, every neutral move removes an edge from a blue 1-path and connects one of the new components to a red 1-path. Every red 1-path is involved in at most one neutral move and edges deleted from the blue 1-paths are pairwise distinct.
  \item the result is still a linear forest
  \item the total overlap increases by at least $\frac{N}{8}$
  \item every subset of the selected neutral moves can be performed simultaneously
\end{itemize}
\end{lemma}

\begin{proof}
Choose one arbitrary neutral move for every small component having at least one neutral move. Color the 1-paths red and blue and only consider neutral moves adding an edge from an endpoint of a red 1-path to a blue 1-path. Whenever two neutral moves would add edges $\{e_1,x\}, \{e_1',x\} \in T_1^*$ incident to the same vertex $x$ on a blue 1-path, then both neighbors $x'$ and $x''$ of $x$ on the blue 1-path satisfy $\{x,x'\},\{x,x''\} \not\in T_1^*$. So we can assign arbitrarily a different deletion of $\{x,x'\},\{x,x''\}$ to each of the neutral moves avoiding removing the same edge twice. Now at most two chosen neutral moves would remove the same edge, one coming from each of its vertices. In this case we discard one of the two neutral moves arbitrarily. If we make the red blue coloring randomly, in expectation at least $\frac{1}{4}\cdot\frac{1}{2}=\frac{1}{8}$ of the initial neutral moves survive. Therefore, we can choose at least that many neutral moves with the best possible coloring. 

For the second property imagine that we first remove all the edges selected for delection from the blue 1-paths. Every subsequently added edge connects an endpoint of a red 1-path to a vertex whose degree was decreased by removing its corresponding edge. Since the deleted edges are pairwise distinct, the maximal degree remains at most two. Moreover, every selected red 1-path is attached to exactly one blue 1-path fragment, so no cycle is introduced. 

This is valid for any subset of the selected neutral moves from which the last property follows.

The third property follows from the definition of neutral move as each increases the overlap by at least one. 
\end{proof}

By Lemma \ref{total num neutral moves} we can perform at least $\frac{1}{8}\epsilon n$ neutral moves in each iteration as long as there is no improving move. As every neutral move increases the overlap and the overlap is bounded by $n-1$, there has to be an improving move after at most $\lceil \frac{n}{\frac{1}{8} \epsilon n} \rceil = \lceil\frac{8}{\epsilon} \rceil$ iterations. It remains to show that this improving move can be obtained by applying a $k$-move for some constant $k$ only depending on $\epsilon$.

\begin{figure}[htbp]
    \centering
    \begin{tikzpicture}[
    x=1cm,y=1cm,
    font=\small,
    bluepath/.style={draw=blue!65!black, line width=0.8pt},
    redpath/.style={draw=red!75!black, line width=0.8pt},
    cut/.style={bluepath,densely dashed},
    newedge/.style={draw=black,line width=0.9pt},
    pending/.style={newedge,densely dotted},
    bvertex/.style={circle,fill=blue!65!black,inner sep=0pt,
                    minimum size=4pt},
    rvertex/.style={circle,fill=red!75!black,inner sep=0pt,
                    minimum size=4pt}
]
    \node[anchor=west] at (-0.65,1.85) {\textbf{(a)} $F_i$};
    \node[anchor=east] at (-0.16,0) {$P$};
    \node[red!75!black] at (0.65,1.45) {$R_1$};
    \node[red!75!black] at (5.3,1.45) {$R_2$};

    \draw[bluepath] (0,0)--(1.3,0);
    \draw[cut] (1.3,0)--node[midway,below=2pt,text=black]
        {\scriptsize delete} (2.7,0);
    \draw[bluepath] (2.7,0)--(4,0)--(5.3,0)--(6.6,0);
    \draw[cut] (6.6,0)--node[midway,below=2pt,text=black]
        {\scriptsize delete} (8,0);
    \draw[bluepath] (8,0)--(9.3,0);

    \draw[redpath] (0,1.15)--(1.3,1.15);
    \draw[redpath] (4,1.15)--(5.3,1.15)--(6.6,1.15);
    \draw[pending] (1.3,1.15)--node[midway,right=2pt]
        {\scriptsize add} (1.3,0);
    \draw[pending] (6.6,1.15)--node[midway,right=2pt]
        {\scriptsize add} (6.6,0);

    \foreach \x in {0,1.3,2.7,4,5.3,6.6,8,9.3}
        \node[bvertex] at (\x,0) {};
    \foreach \x in {0,1.3,4,5.3,6.6}
        \node[rvertex] at (\x,1.15) {};

    \begin{scope}[yshift=-3.05cm]
        \node[anchor=west] at (-0.65,1.70)
            {\textbf{(b)} $F_{i+1}$};

        \fill[black!5,rounded corners=3pt]
            (2.43,-0.30) rectangle (6.88,1.43);
        \draw[black!45,densely dashed,rounded corners=3pt]
            (2.43,-0.30) rectangle (6.88,1.43);
        \node[below=1pt] at (4.65,-0.30) {$Q$};

        \draw[bluepath] (0,0)--(1.3,0);
        \draw[bluepath] (2.7,0)--(4,0)--(5.3,0)--(6.6,0);
        \draw[bluepath] (8,0)--(9.3,0);
        \draw[redpath] (0,1.15)--(1.3,1.15);
        \draw[redpath] (4,1.15)--(5.3,1.15)--(6.6,1.15);
        \draw[newedge] (1.3,1.15)--(1.3,0);
        \draw[newedge] (6.6,1.15)--(6.6,0);

        \foreach \x in {0,1.3,2.7,4,5.3,6.6,8,9.3}
            \node[bvertex] at (\x,0) {};
        \foreach \x in {0,1.3,4,5.3,6.6}
            \node[rvertex] at (\x,1.15) {};
    \end{scope}
    \end{tikzpicture}
    \caption{The 1-path $Q$ in $F_{i+1}$ contains a fragment of the blue 1-path $P$. It arises by removing two edges by neutral moves originating from the red 1-paths $R_1$ and $R_2$ and attaching $R_2$ to one of its endpoints. Preserving $Q$ requires preserving $P$, $R_1$ and $R_2$ in $F_i$, even though $R_1$ is not part of $Q$.
    }
    \label{fig:preserving-paths}
\end{figure}
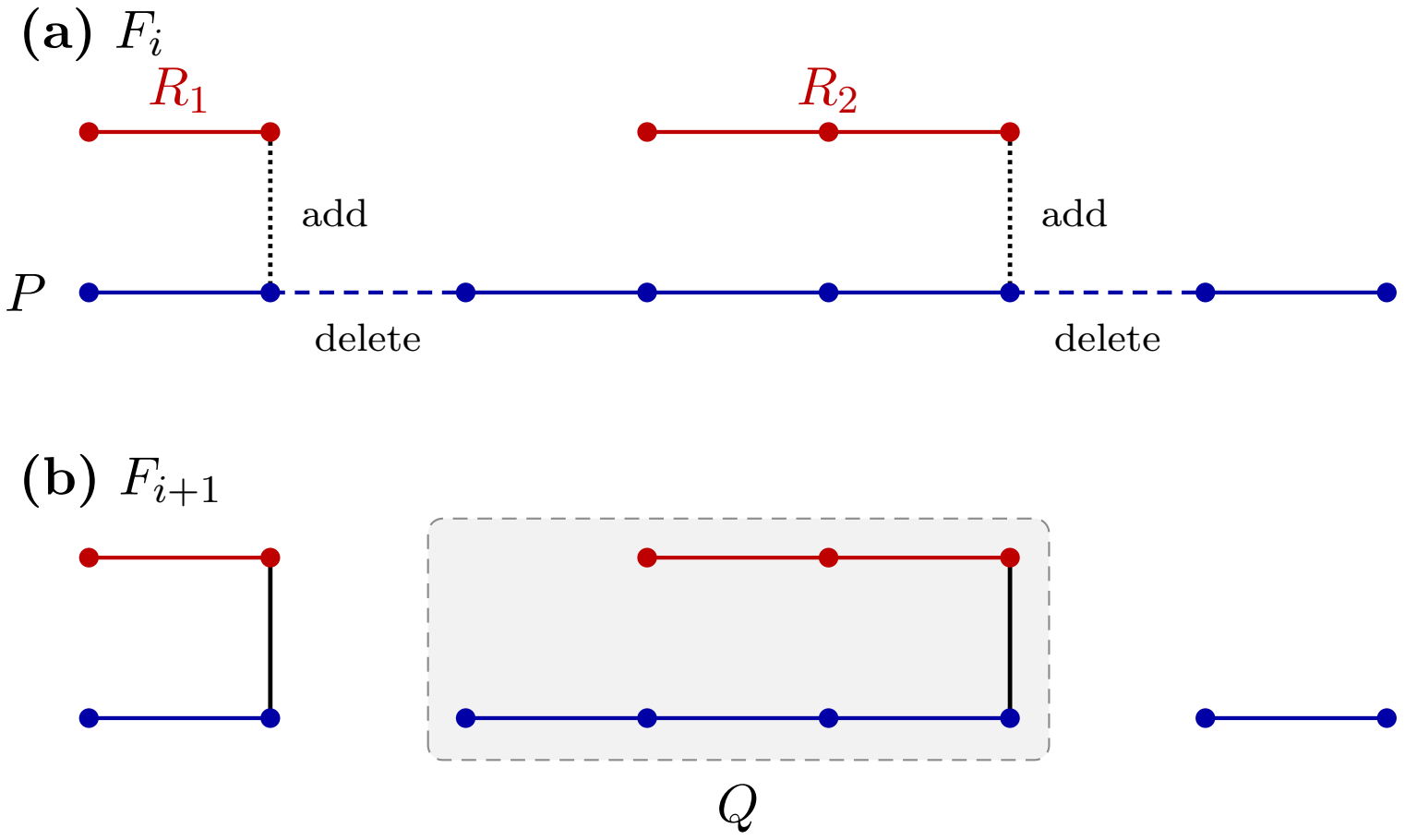

\begin{lemma} \label{bounded support}
Let $F_0,\dots,F_l$ be linear forests obtained by iteratively applying Lemma \ref{parallel execution}. If there is an improving move after $l$ iterations, let the result of that move be the linear forest $F_{l+1}$. Then, there is a linear forest $F'$ such that $\lvert E(F_0) \backslash E(F') \rvert < 18\cdot 3^l$, $\lvert E(F_{l+1}) \rvert = \lvert E(F') \rvert$. Moreover, there is a set of paths $S$ in $F_0$ such that $\lvert S \rvert \leq 2\cdot 3^l$ and $E(F_0)\Delta E(F') \subseteq E(G[V(S)])$. 
\end{lemma}

\begin{proof}
Initially, let $F_0'\coloneqq F_0$. Instead of performing all selected neutral moves we perform in the $i$th iteration a subset of them on $F_i'$ to get $F'_{i+1}$. These moves have the property that they preserve a set of paths $S_i\subseteq \mathcal{P}(F_i)$ we will define iteratively. 
Let $S_{l}$ consist of the two paths involved in the final improving move. Consider a path in $S_{i+1}$, it is either not changed in the $i$th iteration and we can just add it to $S_{i}$. Otherwise it is composed by a part of a blue 1-path bounded by up to two edges deleted by a neutral move from $F_{i}$ (Figure \ref{fig:preserving-paths}). So in order to preserve that path in $F_{i+1}$, we need to preserve the blue 1-path and up to two additional red 1-paths in $F_{i}$ from which the neutral moves originate and perform the neutral moves. We add these neutral moves to $M_i$, the set of neutral moves we perform in the $i$th iteration. Then, we have $\lvert S_i\rvert \leq 3 \cdot \lvert S_{i+1}\rvert$ and $\lvert M_i \rvert \leq 2\lvert S_{i+1} \rvert$.

We show by induction that each path in $S_i$ is a connected component of both $F_i'$ and $F_i$. By definition, $F_0=F_0'$. Assume the statement is true for $i$. As for each neutral move in $M_i$ both involved 1-paths are in $S_i$, we can perform all moves $M_i$ simultaneously. Consider a path in $S_{i+1}$. If it was not modified in the $i$th iteration, then by definition it is also in $S_i$ and the induction hypothesis can be applied directly. Otherwise all moves removing bounding edges of the blue fragment are selected, the fragment is separated from the remainder and all corresponding red 1-paths are attached. Hence, every path in $S_{i+1}$ is also a connected component in $F_{i+1}'$. 

Therefore, we can perform the same improving move involving the two paths in $S_{l}$ on $F'_l$ to get the final linear forest $F'$. Since $\lvert S_{l} \rvert$ = 2, we conclude $\lvert S_i \rvert \leq 2\cdot 
3^{l-i}$. For the total number of neutral moves performed we get an upper bound of:
\begin{align*}
\sum_{i=0}^{l-1} \lvert M_i \rvert \leq 2\sum_{i=0}^{l-1} \lvert S_{i+1} \rvert \leq 4 \sum_{i=0}^{l-1}3^i = 2(3^l-1).
\end{align*}
For each neutral move and the last improving move at most 9 edges are deleted: At most 8 are deleted during the replacement of the 1-path of the short connected component with at most 9 vertices and one more edge is deleted on the blue 1-path. All together at most $9(2(3^l-1)+1) < 18\cdot 3^l$  edges are deleted. Therefore, we have $\lvert E(F_0) \backslash E(F') \rvert < 18\cdot 3^l$. As all neutral moves preserve the size of the linear forest except for the last improving move, we have $\lvert E(F_{l+1}) \rvert = \lvert E(F') \rvert$. Note that all neutral moves of the $i$th iteration only change edges in $S_i$. Since $V(S_{i+1})\subseteq V(S_i)$, we can set $S\coloneqq S_0$ and get that $E(F_0)\Delta E(F') \subseteq E(G[V(S)])$. 
\end{proof}

Combining these results we obtain the main theorem:

\begin{theorem}
For every $\epsilon>0$ every tour $T$ with $\frac{c(T)}{c(T^*)}\geq \frac{11}{10}+\epsilon$ has an improving $22 \cdot 3^{\lceil \frac{8}{\epsilon} \rceil}$-move.
\end{theorem}

\begin{proof}
Given a tour $T$ with $\frac{c(T)}{c(T^*)}\geq \frac{11}{10}+\epsilon$ we start with the linear forest $F_0\coloneqq (V(G), T_1)$. Iteratively, we can perform by Lemma \ref{parallel execution} neutral moves from $\frac{1}{8}$ of the small connected components admitting a neutral move in parallel until the current linear forest admits an improving move. Let $F_i$ be the resulting linear forest after the $i$th iteration. As the number of connected components does not change by neutral moves, we have in every iteration $\frac{n+\lvert \mathcal{P}(F_i)\rvert}{c(T^*)} = \frac{c(T)}{c(T^*)}\geq \frac{11}{10}+\epsilon$. By Lemma~\ref{total num neutral moves}, at least $\epsilon n$ small connected components admit a neutral move. Therefore, by Lemma \ref{parallel execution} the overlap increases by at least $\frac{\epsilon n}{8}$ in every iteration. After $\lceil \frac{8}{\epsilon} \rceil$ iterations the overlap would be at least $\frac{\epsilon n}{8} \lceil \frac{8}{\epsilon} \rceil\geq n$. As the overlap of any linear forest is bounded by $n-1$, there is an improving move at some point after $l<\lceil \frac{8}{\epsilon} \rceil$ iterations. Applying Lemma \ref{bounded support} there is a linear forest $F'$ and a set of paths $S\subseteq \mathcal{P}(F_0)$ with $\lvert E(F') \rvert=\lvert E(F_{l+1}) \rvert>\lvert T_1 \rvert$ and $E(F')\Delta T_1 \subseteq E(G[V(S)])$ with $\lvert S \rvert \leq 2\cdot 3^{l} < 2\cdot 3^{\lceil \frac{8}{\epsilon} \rceil}$. By Lemma \ref{translation k opt paths} there is a $2\lvert S \rvert +\lvert T_1 \backslash E(F') \rvert\leq 4\cdot 3^{\lceil \frac{8}{\epsilon} \rceil} + 18\cdot 3^{\lceil \frac{8}{\epsilon} \rceil} = 22\cdot 3^{\lceil \frac{8}{\epsilon} \rceil}$-move improving the tour $T$.
\end{proof}

For sufficiently large $k$ choose $\epsilon=\frac{8}{\lfloor \log_{3}(\frac{k}{22}) \rfloor}$. Then $22\cdot 3^{\lceil \frac{8}{\epsilon} \rceil} \leq k$. The approximation ratio is at most
\begin{align*}
\frac{11}{10} + \frac{8}{\lfloor \log_{3}(\frac{k}{22}) \rfloor} = \frac{11}{10}+ O\left(\frac{1}{\log k}\right)
\end{align*}
Combining the matching lower bound from Theorem 8.12 in \cite{zhong2019approximation}, we conclude the approximation ratio converges asymptotically to $\frac{11}{10}$.

\subsubsection*{Acknowledgements}
OpenAI's ChatGPT was used in the development of Lemma \ref{parallel execution} and in the generation of the figures.

\bibliography{Approximation_1-2_TSP.bbl}
\end{document}